\IfFileExists{revtex4-2.cls}{%
  \documentclass[aps,prl,twocolumn,superscriptaddress,nofootinbib,longbibliography]{revtex4-2}\def\REVTEX{}}{%
  \documentclass[twocolumn,10pt]{article}\usepackage[margin=0.75in]{geometry}}
\ifdefined\REVTEX\else
  \providecommand{\affiliation}[1]{\date{\small\itshape #1}}
  \newenvironment{acknowledgments}{\paragraph*{Acknowledgments.}}{}
\fi
\usepackage{graphicx,amsmath,amssymb,bm}
\usepackage{color}
\usepackage{soul} 
\setstcolor{red}          % Strikethrough colour
\sethlcolor{yellow}       % Highlight colour
\setulcolor{green}        % Underline colour
\usepackage[dvipsnames]{xcolor}

\begin{document}

\newcommand\boris[1]{#1}
\newcommand\hiroki[1]{#1}  
\newcommand\norihiko[1]{#1}  
\newcommand\yuan[1]{#1} 
\newcommand\claire[1]{#1}  

\title{Superrotation on slow rotators: a Bose--Einstein condensate of cyclozonostrophic turbulence}

\ifdefined\REVTEX
\author{Boris Galperin}
\affiliation{College of Marine Science, University of South Florida, St.\ Petersburg, Florida 33701, USA}
\author{Hiroki Kashimura}
\affiliation{Department of Planetology, Kobe University, Kobe, Japan}
\author{Norihiko Sugimoto}
\affiliation{Department of Physics, Keio University, Yokohama, Japan}
\author{Yuan Lian}
\affiliation{Aeolis Research, Chandler, Arizona, USA}
\author{Claire E. Newman}
\affiliation{Aeolis Research, Chandler, Arizona, USA}

\else
\author{Boris Galperin$^1$, Hiroki Kashimura$^2$, Norihiko Sugimoto$^3$, Yuan Lian$^4$ and Claire E. Newman$^4$}
\date{\small\itshape $^1$College of Marine Science, University of South Florida, St.\ Petersburg, Florida 33701, USA;
$^2$Department of Planetology, Kobe University, Kobe, Japan; $^3$Department of Physics, Keio University, Yokohama, Japan;
$^4$Aeolis Research, Chandler, Arizona, USA}
\fi
\ifdefined\REVTEX\date{\today}\fi
\ifdefined\REVTEX\else\maketitle\fi
\begin{abstract}
The atmospheres of Venus and Titan rotate tens of times faster than the planets. In general circulation models
of both, the zonal spectra have the same form: 90--95\% of the kinetic energy resides in the solid-body mode, a 
Bose--Einstein-like condensate, above a zonal $n^{-5}$ range whose amplitude, measured with the rotation of the
flow rather than of the planet, is of order 1--10. The spectra are insensitive to a hundredfold change of diffusion.
On Venus, baroclinic transient eddies at 50--70$^\circ$ in the cloud layer act as a stabilized negative viscosity 
on the mid- and high-latitude jets.
\end{abstract}
\ifdefined\REVTEX\maketitle\fi

\paragraph{Introduction.}
The superrotation of Venus' atmosphere, about 100~m\,s$^{-1}$ at the cloud top above a planet that turns once 
in 243 Earth days, and that of Titan's stratosphere, have resisted explanation for half a century
\cite{Gierasch1975,RossowWilliams1979,Limaye2007,Flasaretal2005,ReadLebonnois2018,Imamuraetal2020}. On both bodies
the momentum balance of superrotation is cyclostrophic \cite{Leovy1973,Limaye2007}, \boris{as in} hurricanes
\cite{Limayeetal2009}, \boris{where} the rotation of the flow, not of the planet, sets the amplitude of the 
turbulence spectra \cite{Galperinetal2025}. Because an
axisymmetric circulation cannot maintain a maximum of specific absolute angular momentum in the interior of the fluid
\cite{Hide1969,ReadLebonnois2018}, non-axisymmetric motions must transport angular momentum against its gradient. In the 
Gierasch--Rossow--Williams picture \cite{Gierasch1975,RossowWilliams1979}, horizontal eddies return angular momentum equatorward
against the Hadley circulation; Izakov argued instead that quasi-two-dimensional turbulence with an inverse energy flux, and hence
a negative eddy viscosity, drives the superrotation \cite{Izakov2001,Izakov2013,Izakov2016}.

On a rapidly rotating sphere, turbulence self-organizes into the zonostrophic regime
\cite{Chekhlovetal1996,Huangetal2001,Sukorianskyetal2007,Galperinetal2019,GalperinSukoriansky2020}: the zonal ($m=0$) 
spectrum steepens to $E_Z(n)=C_Z(\Omega a)^2n^{-5}$, with $C_Z\simeq0.3$--0.5 \cite{Chekhlovetal1996,Huangetal2001}, while 
the non-zonal residual keeps the Kolmogorov form $E_R(n)\propto n^{-5/3}$; $\Omega$ is the planetary rotation rate, $a$ the 
radius and $n$ the total spherical-harmonic wavenumber. The $\beta$-effect does not arrest the inverse \boris{energy transfer;} 
it makes it anisotropic and channels the energy into zonal jets, \boris{while} large-scale friction halts \boris{it} well below 
the planetary scale \cite{Chekhlovetal1996,Sukorianskyetal2007}. \boris{Without} friction, the inverse \boris{transfer} piles 
energy into the lowest mode the domain allows, \boris{a state} Kraichnan and Montgomery likened to Bose--Einstein condensation
\cite{Kraichnan1967,KraichnanMontgomery1980}; Smith and Yakhot obtained it as a spectral spike above a Kolmogorov range 
\boris{and pointed} to the atmosphere ``constrained by the periodic domain about the earth'' as a candidate
\cite{SmithYakhot1993,SmithYakhot1994}. \boris{Their domain, however, was a doubly periodic square, with neither rotation nor curvature,} and on Earth friction stops the 
inverse \boris{transfer} well before the planetary scale. \boris{On a $\beta$-plane, equilibrium statistical mechanics predicts condensation into zonal modes, but only in a finite domain \cite{SkippNazarenko2022}.}

On Venus and Titan the superrotating flow outruns the planet: its angular velocity, $\Omega_a=u/(a\cos\phi)$, \boris{is} tens
of times $\Omega$. We \boris{show that} the zonostrophic regime reappears with $\Omega$ replaced by $\Omega_a$\boris{---the
cyclostrophic zonostrophic, or briefly \textit{cyclozonostrophic}, regime---that} the superrotation is its condensate, and that 
on Venus the \boris{action of eddies that maintain the jets can be represented} by a stabilized negative viscosity (SNV).

\paragraph{Models and diagnostics.}
For Venus we use the standard \boris{AFES-Venus} run at T159L120 \cite{Sugimotoetal2014a,Sugimotoetal2014b,Kashimuraetal2019}: daily output over one Earth year (357 days), with biharmonic horizontal diffusion damping $n=159$ in 0.01 day, and two otherwise identical runs with this diffusion ten times weaker and ten times stronger. \boris{The} dissipation range \boris{starts} at $n\approx37$--52 between 50 and 62~km; all fits use $n\le30$. \yuan{For Titan we use one Titan year (673 daily} \boris{snapshots) of} \yuan{the TitanWRF model} \boris{\cite{Newmanetal2011}, 15 years after it} \yuan{reached a quasi-steady state, on a $5^\circ$ grid with 55 levels from 1440 to} \boris{$5\times10^{-4}$~mbar.}

Kinetic energy spectra are computed from vorticity and divergence, $E(n,m)=a^2(|\zeta_{nm}|^2+|\delta_{nm}|^2)/[2n(n+1)]$ (doubled for $m\ge1$), normalized so that \boris{$E(n)=\sum_mE(n,m)$ sums to} the area-mean $\tfrac12|\mathbf u|^2$ on a model level \boris{(within} 0.1\% \boris{on Venus} and 1.5\% \boris{on Titan).} The zonal and residual spectra are $E_Z(n)=E(n,0)$ and $E_R(n)=\sum_{m\ne0}E(n,m)$; \boris{$n\approx2\pi a/\lambda$ for \yuan{total horizontal} wavelength $\lambda$. Solid-body} rotation $u=U\cos\phi$\boris{, with equatorial speed $U$,} sits entirely in $(n,m)=(1,0)$, with $E(1)=U^2/3$; we define $\Omega_a=U/a$ from this mode at each level.

\boris{On} Venus the \yuan{dominant} thermal tides are the sun-synchronous composite over the solar day of 116.75 Earth days, and the remainder \boris{are} the transient eddies. For each, the \yuan{time-averaged zonal-mean} momentum flux $F(\phi)=\overline{\langle u'v'\rangle}$ is fitted over $|\phi|<70^\circ$ as
\begin{equation}
F = A_2 S + A_4 \frac{\partial^2 S}{\partial y^2},\qquad S=\frac{\cos\phi}{a}\,\frac{\partial}{\partial\phi}\!\left(\frac{\bar u}{\cos\phi}\right),
\label{eq:fit}
\end{equation}
where \boris{$\bar u(\phi)=\overline{\langle u\rangle}$ is the time-averaged zonal-mean wind,} $y=a\phi$, and $S$\boris{,} the shear of angular velocity, vanishes for solid-body rotation. \boris{Equivalently,} $F=-\nu_2S+\nu_4\dfrac{\partial^2S}{\partial y^2}$ with Laplacian and biharmonic eddy viscosities $\nu_2=-A_2$ and $\nu_4=A_4$: \boris{SNV has $A_2>0$ (negative viscosity) stabilized by $A_4>0$. This is the two-term truncation of Kraichnan's eddy viscosity \cite{Kraichnan1976}, used for eddy--jet interaction in ocean currents \cite{Galperinetal2026snv}. The two terms reflect the two quadratic invariants of the horizontal flow, energy and enstrophy: in two-dimensional turbulence their constant fluxes make the large-scale eddy viscosity negative and require a stabilizing term, and two constraints fix two coefficients. On Venus the fluxes are not constant, but the two transfers into the zonal-mean flow can be measured. The energy conversion is $C=\int FS\cos\phi\,d\phi\big/\!\int\cos\phi\,d\phi$ over the sphere: integrating the zonal-mean momentum equation $\dfrac{\partial\bar u}{\partial t}=-\dfrac{1}{a\cos^2\phi}\dfrac{\partial}{\partial\phi}\left(F\cos^2\phi\right)$ by parts shows that $C$ is the rate at which the eddy flux changes the area-mean kinetic energy of the zonal flow, and, with the opposite sign, that of the eddies. The enstrophy conversion is $C_\zeta=\int\bar\zeta\,\dfrac{\partial\bar\zeta}{\partial t}\cos\phi\,d\phi\big/\!\int\cos\phi\,d\phi$, with $\dfrac{\partial\bar\zeta}{\partial t}$ the eddy tendency of the zonal-mean vorticity $\bar\zeta$. \yuan{Substituting Eq.~(\ref{eq:fit}) into $C$ and $C_\zeta$ gives two linear equations for $A_2$ and $A_4$.} \norihiko{Since $C$ and $C_\zeta$ are projections of $F$ onto $S$ and $\dfrac{\partial^2S}{\partial y^2}$, solving them is a consistency check of the regression, differing from it only in the latitude weighting and domain.} \norihiko{The independent test is} the eddy viscosity of each zonal mode is $\nu(n)=-T(n)/[2K_nE_Z(n)]$, $K_n=[n(n+1)-2]/a^2$, with $T(n)$ the transfer into $(n,0)$ by eddy--eddy interactions in the horizontal advection (tides included); Eq.~(\ref{eq:fit}) corresponds to $\nu(n)\approx-A_2+A_4K_n$.} \norihiko{$A_2$, $A_4$, \yuan{$C$ and $C_\zeta$} refer to the horizontal flux only;} \boris{uncertainties} come from 300 bootstrap resamplings of ten time blocks.

\begin{figure*}[t]
\includegraphics[width=0.94\textwidth]{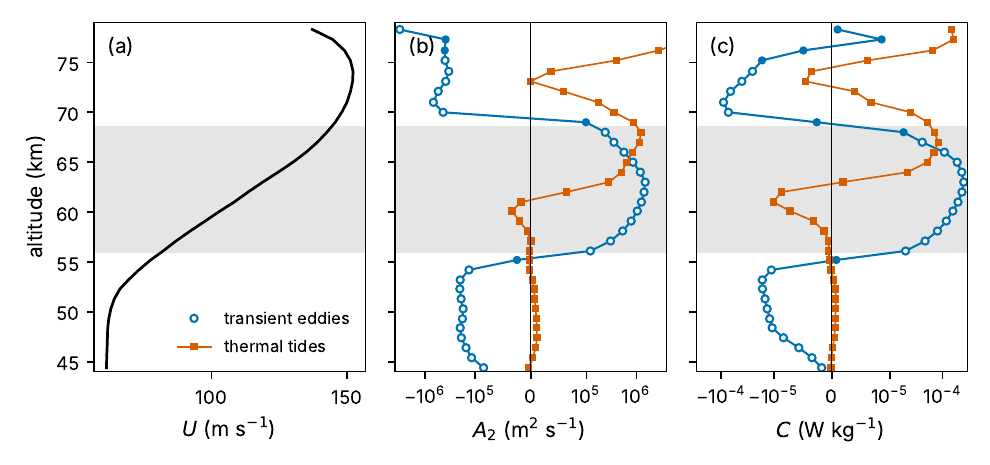}
\caption{AFES-Venus, 44--79~km. (a) Solid-body superrotation speed $U=[3E_Z(1)]^{1/2}$. (b) Laplacian coefficient $A_2$ of Eq.~(\ref{eq:fit}) for transient eddies (circles) and thermal tides (squares); $A_2>0$ is negative viscosity. (c) Conversion $C$ from eddies to the zonal-mean flow. Open circles, signs that hold in at least 90\% of bootstrap resamplings. Gray band, the SNV layer 56--68~km. Symmetric-log axes.}
\label{fig:prof}
\end{figure*}

\paragraph{The condensate.}
The solid-body mode gives $U=61$~m\,s$^{-1}$ at 44--50~km, 113 at 62~km and 152 at 73--74~km on Venus [Fig.~\ref{fig:prof}(a)], $\Omega_a/\Omega=34$--84, and $U=145$\boris{--188~m\,s$^{-1}$ between} 8.8 and 0.11~mbar on Titan, $\Omega_a/\Omega=12$--16. \boris{It} holds 90\% of the kinetic energy at 53~km and 94\% at 62~km on Venus, and 92--95\% between 28 and 0.02~mbar on Titan. If the planetary rotation set the spectrum, $E(1)$ would be of order $C_Z(\Omega a)^2$; \boris{instead,}
\begin{equation}
\frac{E(1)}{C_Z(\Omega a)^2}=\frac{1}{3C_Z}\Bigl(\frac{\Omega_a}{\Omega}\Bigr)^{2},
\label{eq:crit}
\end{equation}
which with $C_Z=0.5$ is 760--4700 on Venus and 100--170 on Titan. \boris{With} $U$ the fastest zonal wind, \boris{$\Omega_a/\Omega\approx0.01$} on Jupiter, 0.04 on Saturn, 0.06--0.09 on Earth and at most 0.4 on Mars, \boris{and} Eq.~(\ref{eq:crit}) is below 0.1 except on Mars: \boris{the} criterion separates the slow rotators from the rest of the Solar System by at least three orders of magnitude. The lowest mode holds energy far above the level the cascade range would assign: it is a condensate.

\begin{figure*}[t]
\includegraphics[width=0.94\textwidth]{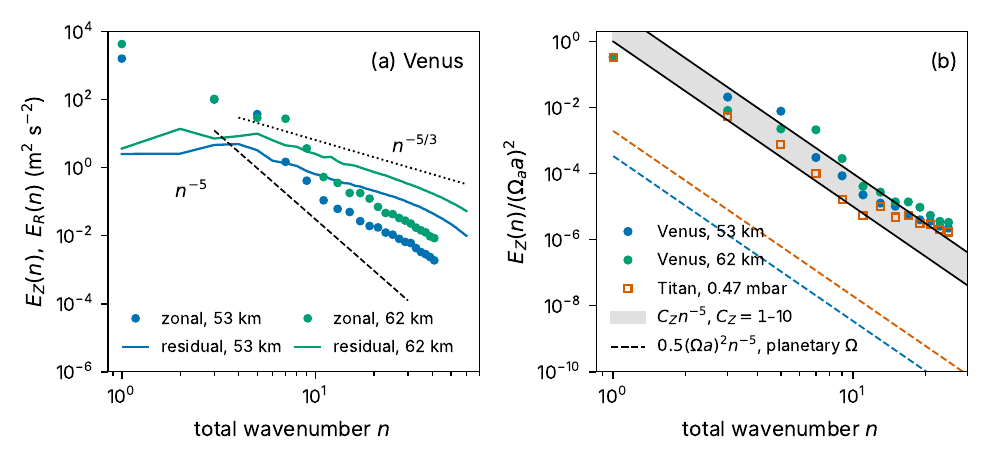}
\caption{Time-mean kinetic energy spectra. (a) AFES-Venus: zonal ($m=0$, odd $n$, circles) and residual (sum over $m\neq0$, lines) spectra at 53 and 62~km, with $n^{-5}$ and $n^{-5/3}$ references. (b) Zonal spectra scaled by $(\Omega_aa)^2=3E(1)$, odd $n$: Venus at 53 and 62~km and Titan (TitanWRF) at 0.47~mbar. The spike at $n=1$ is the condensate. Shaded band, $C_Zn^{-5}$ with $C_Z=1$--10; dashed lines, $0.5(\Omega a)^2n^{-5}$ with the planetary $\Omega$ for Venus at 53~km (blue) and Titan (orange). On Titan, modes above $n\approx11$ lie at the grid-scale floor of the $5^\circ$ model.}
\label{fig:spec}
\end{figure*}

\begin{figure*}[t]
\includegraphics[width=0.94\textwidth]{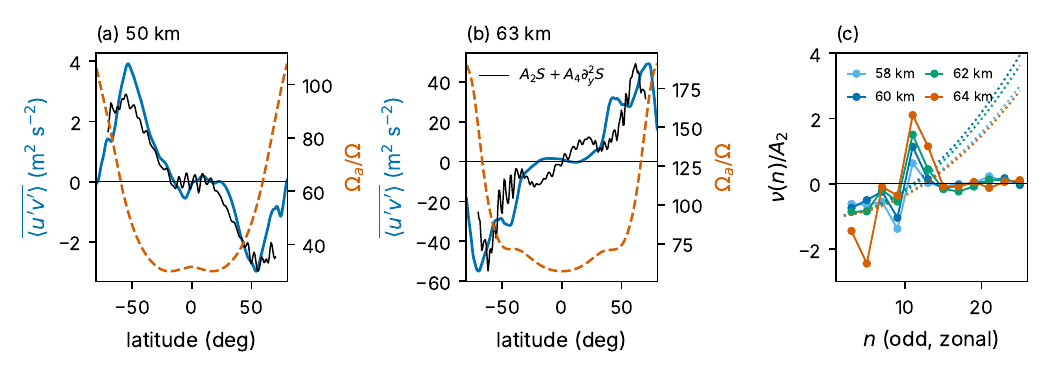}
\caption{AFES-Venus: transient-eddy momentum flux $\overline{\langle u'v'\rangle}$ (solid), \boris{its fit by Eq.~(\ref{eq:fit}) over $|\phi|<70^\circ$ (thin line)} and angular velocity of the zonal flow $\Omega_a/\Omega$ (dashed) at (a) 50~km, \boris{where} the flux is down the gradient of $\Omega_a$, \boris{and (b)} 63~km, \boris{where} it is up the gradient. \boris{(c) Spectral eddy viscosity of the odd zonal modes, $\nu(n)/A_2$, at four levels of the SNV layer; dotted, $-1+(A_4/A_2)K_n$ from} Eq.~(\ref{eq:fit}).}
\label{fig:lat}
\end{figure*}

The range below the condensate is organized by the same rotation [Fig.~\ref{fig:spec}(b)]. The even zonal modes are nearly empty because the flow is equatorially symmetric. Over the odd modes $n=3$--15, the compensated amplitude $C_Z=n^5E_Z(n)/(\Omega_aa)^2=n^5E_Z(n)/[3E(1)]$ has median 5.1 on Venus at 53~km (fitted slope $-5.3$) and 10.6 at 62~km (slope $-4.2$), and 1.7 on Titan at 0.47~mbar (1.5--2.7 between 8.8 and 0.11~mbar), where only $n\lesssim11$ lies above the grid-scale floor. Measured with $\Omega_a$, $C_Z$ is of order 1--10 on both bodies; measured with $\Omega$, \boris{it} would \boris{be} larger by $10^2$ to $7\times10^3$. Because $\Omega_a$ enters through the condensate, $C_Z$ measures the tail against the condensate; \boris{the content of the result is} that two bodies whose $\Omega_a/\Omega$ differ by a factor of two to seven give the same order of $C_Z$\boris{. The} \norihiko{values exceed the} \boris{0.3--0.5} \norihiko{of forced simulations on the sphere \cite{Chekhlovetal1996,Huangetal2001};} \boris{Jupiter gives} \norihiko{$C_Z\approx2$ \cite{Galperinetal2014}.} \boris{The} \norihiko{origin of the difference is open,} \boris{as is the weighting by which} $\Omega_a$\boris{,} itself a field, \boris{sets $C_Z$:} at 63~km \boris{on Venus} it rises from $58\Omega$ at the equator to $190\Omega$ at $80^\circ$ [Fig.~\ref{fig:lat}(b)].

The condensate is a vertically sheared solid-body mode, \boris{defined level by level:} $U$ \boris{rises from 82 to 143~m\,s$^{-1}$ between 56 and 68~km on Venus and} nearly doubles between 28 and 0.47~mbar \boris{on Titan, where} a single vertical structure carries 98\% of its temporal variance.

The spectra depend \boris{neither} on the dissipation \boris{nor on} the \boris{model. With} tenfold weaker and stronger diffusion, $U$ changes by \boris{at most 11\%, $C_Z$} by a factor of 1.5, the zonal slopes by 0.4 and the residual amplitude by 20\%, \boris{as the AFES-Venus superrotation itself is insensitive to diffusion \cite{Sugimotoetal2023}. In TitanMPAS \cite{LianetalMPAS2026}, with a different dynamical core and with topography, at $4^\circ$, $2^\circ$ and $1^\circ$, the condensate holds 84--94\% of the kinetic energy, $C_Z$ measured with $\Omega_a$ stays between 1.4 and 10, and the zonal slope approaches $-5$ as the resolution increases, from about $-6$ at $4^\circ$ to between $-3.9$ and $-5.1$ at $1^\circ$.}

\paragraph{Why one jet.}
\boris{Zonostrophy} requires a wide range between the forcing and the planetary scale: with \boris{baroclinic} forcing near the internal Rossby radius $L_{RI}$, the Burger number \boris{$\mathrm{Bu}=(L_{RI}/a)^2$ must be $\lesssim10^{-2}$}, \boris{as on} Jupiter ($8\times10^{-4}$) and Saturn ($2\times10^{-5}$), \boris{which have many jets} \cite{Galperinetal2019}. With the Coriolis parameter of the flow, $2(\Omega+\Omega_a)\sin45^\circ$, $L_{RI}\approx1500$--1900~km and $\mathrm{Bu}=0.06$--0.10 on Venus at 53--66~km, and $L_{RI}\approx1200$--1400~km and $\mathrm{Bu}=0.2$--0.3 on Titan at 0.1--9~mbar. The forcing sits at $n\approx15$ on Venus and \boris{9} on Titan, and the external Rossby radius is 1--2$a$. The chain of scales \boris{of} zonostrophy \cite{Galperinetal2010,Galperinetal2019} is compressed into the lowest wavenumbers, and the inverse transfer has nowhere to go but \norihiko{the lowest horizontal modes, and the $n=1$ mode is filled from other levels by the vertical eddy flux}: a single jet, the condensate. The last inequality of \boris{the} chain was introduced to exclude condensation \cite{Galperinetal2019}; on slow rotators it fails.

\paragraph{The residual range.}
On Venus the residual follows $E_R=An^{-5/3}$ [Fig.~\ref{fig:spec}(a)]: over $n=4$--25, $A=32$~m$^2$\,s$^{-2}$ with slope $-1.86$ at 53~km and $A=114$~m$^2$\,s$^{-2}$ with slope $-1.70$ at 62~km. The anisotropy per mode, $E_Z/(E_R/2n)$, is 10--200 at $n=3$--9 and about 4 \boris{beyond $n\approx11$:} zonally dominated large scales over a nearly isotropic Kolmogorov range, as in zonostrophic turbulence \cite{Huangetal2001,Sukorianskyetal2007}. On Titan the residual \boris{($A=1.2$~m$^2$\,s$^{-2}$, slope} $-2.5$) is not resolved \boris{at $5^\circ$,} and we do not use it.

\paragraph{Stabilized negative viscosity on Venus.}
Between 56 and 68~km, \boris{where $U$ increases from 82 to 143~m\,s$^{-1}$,} the \norihiko{baroclinic} transient eddies, \norihiko{mainly at 50--70$^\circ$ \cite{Sugimotoetal2014a},} carry momentum up the gradient of $\Omega_a$ \boris{[Fig.~\ref{fig:prof}(b,c)]:} $A_2$ reaches $+1.5\times10^6$~m$^2$\,s$^{-1}$ at 63~km, $A_4>0$, and $C>0$\boris{.} \norihiko{$A_2>0$ and $C>0$ hold in at least 97\% of resamplings at 56--67~km ($C>0$ in 85\% at 68~km), and $A_4>0$ in at least 96\% at 58--68~km.} \boris{At 63~km the flux is poleward in both hemispheres, 30--50~m$^2$\,s$^{-2}$ at 60--70$^\circ$, and the fit follows it [Fig.~\ref{fig:lat}(b);} $R^2=0.8$--0.9 at \boris{58--63~km]; above 64~km the fit degrades ($R^2=0.2$--0.3 at 66--68~km), but the signs remain robust. The negative and positive terms balance at $\ell=(A_4/A_2)^{1/2}\approx470$--540~km at 58--64~km. \norihiko{As a consistency check, $A_2$ solved from $C$ and $C_\zeta$} agrees with the regression within 15\% at 57--66~km and $\ell=400$--570~km at most levels, while $A_4$ alone is less well constrained. \norihiko{The independent test,} the spectral eddy viscosity\norihiko{, has} the same structure [Fig.~\ref{fig:lat}(c)]: at 57--64~km $\nu(n)$ is negative at $n=3$--9, with $\nu(3)=-(0.6$--$1.0)A_2$, changes sign between $n=9$ and 11, consistent with $a/\ell\approx12$, and has a positive cusp at $n=11$--13, as Kraichnan's eddy viscosity has \cite{Kraichnan1976}; at higher $n$ it is small, and the two-term form, a truncation about the crossover, overestimates it. The transfer into the solid-body mode is $10^{-18}$~W\,kg$^{-1}$, against $10^{-5}$--$10^{-4}$ into $(3,0)$: the negative viscosity lifts energy to $n=3$, the largest scale the horizontal eddies can reach. As the flow is not two-dimensional, we do not compare the amplitude with two-dimensional theory; the SNV structure itself persists throughout the} \norihiko{layer.}

Below 55~km the signs reverse: \boris{at 50~km the flux is equatorward, down the gradient [Fig.~\ref{fig:lat}(a)], and} the eddies act as an ordinary viscosity; \boris{at $|\phi|<20^\circ$ the Rossby--Kelvin waves accelerate the flow by 0.17~m\,s$^{-1}$\,day$^{-1}$ at 53~km through a down-gradient flux \cite{Takagietal2022,Takagietal2023,Takagietal2026}.} Above 69~km the transient eddies reverse again, and the thermal tides, weak below 63~km, take over the feeding of the mean flow, in agreement with cloud-top observations \cite{Horinouchietal2020}. \norihiko{The tide composite built from each of the three solar days separately gives the same signs of $A_2$ and $C$ at 58--60 and 64--67~km; only near the change of sign at 61--63~km does it vary.}

\paragraph{The route to the condensate.}
Horizontal eddy fluxes cannot fill the condensate: the $n=1$ mode carries the relative angular momentum \boris{of each level,} and the horizontal eddy flux $\overline{u'v'}\cos^2\phi$ has zero global integral. The mode can only be filled from other levels. In AFES-Venus the transient eddies carry angular momentum upward between 54 and 67~km and deposit it in the condensate at 61--71~km; over 55--68~km they supply $+0.36$~W\,m$^{-2}$ to it, against $-0.13$ by the tides and $-0.20$ by the \boris{Eulerian-mean} circulation. \norihiko{At 63~km and 50--70$^\circ$} \boris{they} \norihiko{accelerate the flow by 3.3~m\,s$^{-1}$\,day$^{-1}$, two thirds of it through the vertical flux, and the vertical energy conversion ($2.1\times10^{-4}$~W\,kg$^{-1}$) is comparable to the horizontal one ($2.4\times10^{-4}$~W\,kg$^{-1}$). \boris{This is robust to how the tides are separated: with the tide composite built from each solar day separately, the transient eddies accelerate the flow by 3.2--3.3~m\,s$^{-1}$\,day$^{-1}$ and the tides by $-0.8$ to $-1.2$~m\,s$^{-1}$\,day$^{-1}$, and $A_2$ and $C$ at 63~km change by less than 2\%.} In the transformed Eulerian-mean form the residual circulation supplies} \boris{it} \norihiko{\cite{Takagietal2026}; the two are decompositions of the same budget.} In TitanWRF the vertical eddy flux is downward between 0.03 and 4~mbar, the horizontal transient eddies extract energy from the zonal flow at 0.1--3~mbar, and above about 0.3~mbar the resolved fluxes \boris{leave a source in} the angular-momentum budget of the condensate. \boris{With negligible explicit sponge and boundary-layer tendencies and no horizontal diffusion, the source lies in the polar filter \cite{Lianetal2025}, indirect sponge effects or discretization error \cite{Lebonnoisetal2012}, and the route in TitanWRF is not yet diagnosed.}

\paragraph{Large-scale friction.}
\boris{On rapid rotators, large-scale friction halts the inverse transfer and sets the extent of the $n^{-5}$ range, not its amplitude \cite{Sukorianskyetal2007,Galperinetal2010}. On Venus surface drag acts only in the boundary layer; at the levels of the condensate the friction is its loss of energy to the tides and the Eulerian-mean circulation, which redistribute angular momentum vertically, while the explicit dissipation is ten times weaker. As a linear drag on the solid-body mode, $\alpha=-T_{\rm loss}(1)/[2E(1)]$, with $T_{\rm loss}(1)$ the energy input to $(1,0)$ by the tides and the mean circulation, $\alpha=(5$--$10)\times10^{-8}$~s$^{-1}$ at 62--68~km: a spin-down time of 110--210 days, and $\alpha/\Omega_a=(3$--$5)\times10^{-3}$. With $\epsilon=C$, the eddy velocity from $\epsilon=2\alpha U_e^2$ and $\beta_a=2\Omega_a/a$, the zonostrophy index $R_\beta=L_{Rh}/L_\beta$, with $L_{Rh}=(2U_e/\beta_a)^{1/2}$ and $L_\beta=(\epsilon/\beta_a^3)^{1/5}$, is 3.3--3.9 at 62--68~km, above the zonostrophic threshold of about 1.5 \cite{Sukorianskyetal2007,Galperinetal2010}, and $L_{Rh}=0.3$--$0.6\,a$\norihiko{; with the inverse energy flux, 9--15\% of $C$, as $\epsilon$, $R_\beta\propto\epsilon^{1/20}$ drops only to 2.9--3.5 and $L_{Rh}$ to 0.2--0.4$a$}: the weak friction stops the inverse transfer only near the planetary scale, where the condensate forms.}

\paragraph{Discussion.}
On two slow rotators, in two independent models, the superrotation has the spectral form of a Bose--Einstein condensate of cyclozonostrophic turbulence: a spike in the solid-body mode above a zonal $n^{-5}$ range whose amplitude, measured with the rotation of the flow, is of order 1--10. \boris{With the absolute rotation $\Omega+\Omega_a$ in place of $\Omega$, one law, $E_Z(n)=C_Z[(\Omega+\Omega_a)a]^2n^{-5}$, covers fast and slow rotators: on the giant planets $\Omega_a\ll\Omega$, and $C_Z\approx2$ on Jupiter \cite{Galperinetal2014}; on Titan and Venus $\Omega_a$ dominates, and $C_Z$ stays of order 1--10 across a factor of 600 in planetary rotation rate.} On Venus the eddies that maintain the \norihiko{mid- and high-latitude} jets act as SNV, \boris{but} \norihiko{the condensate receives its angular momentum through the vertical eddy flux, a} \boris{route that planar two-dimensional theory} \norihiko{does not} \boris{have. This} \norihiko{is consistent with} Izakov's view that turbulence drives the superrotation, with \norihiko{qualifications: the horizontal negative viscosity is confined to the cloud layer and stabilized, and the attribution of the vertical supply depends on the budget framework\textemdash in the Eulerian-mean budget the vertical eddy flux supplies the condensate, whereas in the residual-circulation budget the mean circulation does \cite{Takagietal2026,Sugimotoetal2019}.} \boris{On Titan, whether the turbulence fills the condensate remains to be shown.}

\boris{Open} problems \boris{remain.} (i) Uniqueness: whether the condensate is the attractor of the forced, rotating atmosphere, independent of the initial state. \boris{In AFES-Venus without thermal tides, a motionless state and an imposed solid-body superrotation evolve to the same state with the same total angular momentum \cite{Sugimotoetal2019}; whether this holds with thermal tides, and whether that state has the $n^{-5}$ range, remains to be tested.} (ii) The route: whether the opposite signs of the vertical eddy flux belong to the planets or to the models requires closed budgets, other Titan models and higher resolution; the superrotation index is about 11 in the $1^\circ$ TitanMPAS model and 16 in TitanWRF at $5^\circ$ \cite{LianetalMPAS2026}. (iii) Universality: whether $C_Z$ with $\Omega_a$ is constant as forcing, damping and $\Omega_a/\Omega$ vary. (iv) \boris{Closure: what sets} the \boris{amplitude} of the \boris{condensate against the weak friction,} and \boris{whether} the \boris{crossover of $\nu(n)$ near $n\approx10$ is set by the eddies or by the numerics.} (v) Exoplanets: \boris{the radius, the rotation period $P$ (the orbital period if tidally locked) and the Doppler wind speed give $\Omega_a/\Omega=UP/(2\pi a)$; superrotating hot Jupiters, with $\Omega_a/\Omega$ of order one, fall far below the threshold, and the candidates are slowly rotating planets with thick atmospheres. A condensate, rotating nearly as a solid body, has two further signatures: features return with the period $P/(1+\Omega_a/\Omega)$, the same at all latitudes, as the four-day clouds over the 243-day rotation of Venus, which measures $\Omega_a$ independently of the Doppler shift; and the spectral lines are broadened as by a solid body rotating at $\Omega+\Omega_a$, not by an equatorial jet.}

\begin{acknowledgments}
We thank D.~W.~Waugh for introducing us to the TitanWRF developers, and J.~Shultis and 
A.~D.~Toigo for discussions. \norihiko{This study was supported by JSPS KAKENHI 24H00021/25K24624,
23H00150, 23H01249/23K25945,} \norihiko{25K07402, 25K01051 and in part by the Collaborative 
Research Program of Research Institute for Applied Mechanics, Kyushu University 
and the PPARC joint research program of Tohoku University.} \hiroki{The Venus simulations}
\boris{were conducted} \hiroki{under the Earth Simulator Proposed Research Projects titled
``High resolution general circulation simulation 
of Venus and Mars atmosphere using AFES'' and ``High-resolution simulation and data assimilation
of atmospheric general circulation in Venus and Mars using AFES''; the simulations were performed
on the Earth Simulator with the support of JAMSTEC. This study was also supported by JST 
FOREST Program, Grant Number JPMJFR212R and by MEXT Next-Generation Computational Science 
Global Reach \& Innovation Program (Generative AI Spec-Driven Breakthrough of SCALE Modeling) 
Japan Grant Number JPMXP1920260210.} \claire{TitanWRF development was supported by grants from NASA's Outer Planets Research program (grant number NNX11AM35G) and NASA Astrobiology Institute ``Habitability of Hydrocarbon Worlds: Titan and Beyond'' funding via JPL subcontract \#1643481, and simulations were performed using the High End Computing facility at NASA Ames.}
\end{acknowledgments}

\providecommand{\newblock}{}

\end{document}